\documentclass[aps,prc,10pt,longbibliography,superscriptaddress,amsmath,showpacs,twocolumn,nofootinbib]{revtex4-2}

\usepackage[ngerman,english]{babel}
\usepackage{graphicx}
\usepackage{booktabs}
\usepackage{tikz}
\usepackage[unicode,hidelinks]{hyperref}

\usepackage{mathtools}

\usepackage{physics}
\usepackage{nicefrac}
\usepackage{orcidlink}

\newcommand{\Ry}{\mathrm{Ry}_e}
\newcommand{\aB}{a_e}

\hypersetup{
    pdftitle={Universal indirect few-exciton bound states},
    pdfauthor={Julian F\"uhrer, Hans-Werner Hammer, Dam Thanh Son},
    pdfview=FitB,
    pdfstartview=FitB
}

\begin{document}

    \title{Universal indirect few-exciton bound states}

    \author{Julian F\"uhrer\,\orcidlink{0009-0003-4470-6419}}
    \email{julian.fuehrer@stud.tu-darmstadt.de}
    \affiliation{Technische Universität Darmstadt, Department of Physics, Institut f\"ur Kernphysik, 64289 Darmstadt, Germany}

    \author{Hans-Werner Hammer\,\orcidlink{0000-0002-2318-0644}}
    \email{Hans-Werner.Hammer@physik.tu-darmstadt.de}
    \affiliation{Technische Universität Darmstadt, Department of Physics, Institut f\"ur Kernphysik, 64289 Darmstadt, Germany}
    \affiliation{Helmholtz Forschungsakademie Hessen f\"ur FAIR (HFHF)
    and ExtreMe Matter Institute EMMI, GSI Helmholtzzentrum f\"{u}r Schwerionenforschung GmbH, 64291 Darmstadt, Germany}

    \author{Dam Thanh Son\,\orcidlink{0000-0003-1662-4777}}
    \email{dtson@uchicago.edu}
    \affiliation{Leinweber Institute for Theoretical Physics, University of Chicago, Chicago, Illinois 60637, USA}

    \date{\today}

\begin{abstract}
Indirect biexcitons in two-dimensional electron--hole bilayers are known to unbind
above a critical interlayer separation $d_c$. We point out that just below $d_c$ the biexciton is a universal
exponentially shallow two-dimensional halo state. This implies the existence of polyexciton states with universal properties.
Solving the generalized Skorniakov--Ter-Martirosian equation
for excitons carrying electron and hole spin indices, with resonant
singlet--singlet pair interactions, we show that the leading-order theory has exactly one triexciton bound state. Its binding energy is
$B_3=1.2256847162(1)\,B_2$,
where $B_N$ denotes the total binding relative to
$N$ free excitons. In this scenario, this leading-order state
exists near threshold for any fixed positive electron--hole mass ratio,
and its dissociation threshold coincides with $d_c$.
A renormalization-group-improved mean-field argument predicts
self-bound polyexcitons for $1\ll N\ll N_{\rm crit}$, with
$B_{N+1}/B_N \to 1.711$ and characteristic radii satisfying
$R_{N+1}/R_N \to 0.765$. The upper particle-number scale $N_{\rm crit}$
grows inversely with $d_c-d$. We compare the universal scaling
with explicit correlated-Gaussian results for $N=3$--$8$. The energy sequence approaches the scaling limit and shows a pronounced even--odd
pattern; its numerical and contact-limit uncertainties are assessed separately.
\end{abstract}

\maketitle
\textit{Introduction.} Spatially indirect excitons, bound states of electrons and holes confined to two
parallel 2D layers separated by a distance $d$, have long been a workhorse of
exciton physics \cite{butov2017excitonic,rivera2018interlayer,  Urbaszek2018,regan2022emerging}. The suppressed electron--hole overlap extends their radiative
lifetime by orders of magnitude relative to direct excitons, allowing cold and
dense exciton gases to be accumulated. Landmark experiments include macroscopic
spatial ordering and spontaneous coherence in GaAs coupled quantum
wells~\cite{Butov,High} and, more recently, interlayer excitons in
transition-metal-dichalcogenide heterobilayers~\cite{Rivera}. Throughout this paper
we use the standard minimal model: one conduction and one valence band,
spin-$\tfrac12$ electrons (mass $m_e$) and holes (mass $m_h\ge m_e$,
$\sigma\equiv m_e/m_h$) with zero-thickness layers. We measure lengths in units
of the effective electron Bohr radius
$\aB=4\pi\epsilon_0\epsilon_r\hbar^2/(m_e e^2)$ and energies in units of
$\Ry=\hbar^2/(2m_e\aB^2)$, where $\epsilon_r$ is the background relative
permittivity. 

An indirect exciton carries a permanent dipole $ed\aB$ normal to the layers, so two
excitons repel at large distance, $V(r)\simeq 2d^2/r^3$, while at short range
exchange and correlation may produce attraction. Whether the attraction wins and an indirect biexciton exists was debated for some time: at $d=0$
the biexciton is well established (binding $0.386\,\Ry$ at $\sigma=1$), and diffusion Monte Carlo data at $d>0$ seemed to imply that it survives at all
$d$~\cite{Tan}. Meyertholen and Fogler (MF)~\cite{MF} established a finite
dissociation threshold using analytical bounds and stochastic variational
calculations: the biexciton exists only below $d_c(\sigma)\le 1$.
Their estimate $d_c=0.87\pm0.01$ at $\sigma=1$ carries a fit uncertainty;
subsequent Monte Carlo calculations have revisited the threshold~\cite{MSP2023}.
Near threshold the binding vanishes with an essential singularity.
For $d_c-d\ll K$, the leading form is
\begin{equation}
\begin{aligned}
B_2(d)&\simeq E_0 \,e^{-{K}/{(d_c-d)}},\quad
E_0=\frac{8}{e^{6\gamma}}\Big(\frac{\sigma}{1+\sigma}\Big)^{3}\frac{1}{d^4},
\end{aligned}
\label{eq:EB}
\end{equation}
where $\gamma=0.5772\ldots$ is the Euler--Mascheroni constant and $K\sim 1$ at
$\sigma\sim 1$. The parameter $K$ depends on short-distance matching;
it is denoted $D$ in Ref.~\cite{MF}. Higher matching terms can change the prefactor $E_0$ by a factor of
$\mathcal O(1)$.
For small $\sigma$ its Born--Oppenheimer behavior is
$K\sim e^{-1/\sqrt\sigma}$~\cite{MF}.
The proposed halo states concern a clean, unconfined bilayer close to
its binding threshold; a material-specific realization also requires
control of screening, confinement and spin splittings. For the four-state
theory used here, a sufficient condition is $\Delta_{\rm spin}\ll B_2$,
where $\Delta_{\rm spin}$ denotes relevant internal-state splittings.
At fixed nonzero splitting this hierarchy eventually fails as $d\to d_c$;
the spin-degenerate and fixed-splitting threshold limits are different.

Wang and Kittel~\cite{WK} gave an argument for the maximum number of
excitons in a bound polyexciton based on a chemical-bond picture: the two
electrons pair into a spin singlet occupying a common nodeless orbital,
and the two holes do the same. A third exciton cannot place its electron
in that orbital, disfavoring larger single-valley complexes.  Additional carrier ``flavors'' relax the restriction
but do not by themselves guarantee binding. In diamond, where a valley
degree of freedom supplies extra flavors, polyexcitons up to $N=6$ have
been observed~\cite{Omachi}; quantum Monte Carlo calculations in two-valley
electron--hole bilayers find them up to $N=4$ at small $d$~\cite{PRB110}.

However, the Wang and Kittel argument \cite{WK} does not exclude the weak, spatially
extended halo bound state considered here.
Near $d_c$, the exponentially
shallow biexciton brings the exciton system into the universal zero-range
regime of two-dimensional bosons analyzed by Hammer and Son (HS)~\cite{HS},
with $d$ playing the role of the tunable interaction strength.
Ren and Aleiner~\cite{RA} already calculated exciton-motivated trimer spectra
for two bright-exciton species, with like-species repulsion and unlike-species
attraction. Here, we retain all four electron--hole spin states and their
singlet--singlet recoupling. We identify the controlled halo regime near
the biexciton dissociation threshold where the structure of the excitons and the details of their interactions are not resolved.

The observation underlying everything below is that Eq.~(\ref{eq:EB}) places the biexciton system, for $d$ slightly below $d_c$, in the regime studied by HS
for 2D bosons: a two-body bound state whose size,
$R_2\sim[M_X B_2/\hbar^2]^{-1/2}$ with
$M_X=m_e+m_h$, exceeds the natural interaction range
$\ell\sim\max(\aB,b)$ by an exponentially large factor. Here $\aB$, our
unit of length, is the scale of the exciton size and hence of the short-range
(exchange--correlation) part of the exciton--exciton potential, while
$b/\aB=8\mu d^2$, with $\mu=(1+\sigma)/(2\sigma)$ and $d$ measured in units of $\aB$, is the dipolar length of Ref.~\cite{MF}.
Put differently, $b$ is the distance beyond which the dipolar tail $2d^2/r^3$ is a
small perturbation. Near $d_c$, $b$ dominates over $a_e$ ($b/\aB=8d_c^2\simeq6$ at $\sigma=1$). In this
region, we have
\begin{equation}
\ln (R_2/\ell) = \frac{K}{2(d_c-d)} + \mathcal{O}(1).
\label{eq:window}
\end{equation}
Thus, the two-exciton problem is characterized by the single scale
$B_2(d)$, and few-body observables are universal. The dipolar tail $V\sim2d^2/r^3$ is perturbatively small at halo
distances $r\gg b$, allowing a leading contact description matched to
$B_2$. Beyond leading order the tail must be treated explicitly; it
need not reduce to an analytic effective-range correction.
Constituent exchange at these large separations is exponentially small.

Throughout this manuscript, $B_N$ is the positive total binding relative to $N$ free
excitons, while $S_N=B_N-B_{N-1}$ is the single-exciton separation energy.
We write $R_N$ for a characteristic cluster radius; its convention for
the droplet calculation is specified below.


\textit{Effective field theory for triexcitons.} The exciton is described by a boson field $\psi_{\alpha a}(x)$ in the
$(\tfrac12,\tfrac12)$ of $SU(2)_e\times SU(2)_h$ ($\alpha$: electron spin, $a$: hole
spin), the bosonic analog of the nucleon field. An $s$-wave pair of such bosons may
occupy the internal channels $(S_e,S_h)=(0,0)$ or $(1,1)$; Bose symmetry restricts
the mixed channels to odd partial waves, consistent with constituent fermion exchange symmetry. We assume that only the $(0,0)$ channel is fine-tuned near $d_c$,
so the resonant interaction is carried by the bi-singlet dimeron $\mathcal D$, with the Lagrangian
\begin{equation}
\mathcal{L}
= \psi^\dagger_{\alpha a}\Big(i\partial_t+\frac{\nabla^2}{2}\Big)\psi_{\alpha a}
- \frac{g}{2}\,\mathcal D^\dagger\mathcal D
+ \frac{g}{2}\big(\mathcal D^\dagger \mathcal{O} + \mathcal{O}^\dagger\mathcal D\big),
\label{eq:Lint}
\end{equation}
where $\mathcal{O}=\frac{1}{2}\epsilon^{\alpha\beta}\epsilon^{ab}\,\psi_{\alpha a}\psi_{\beta b}$, and
we use units with $\hbar=M_X=1$. Here, $M_X=m_e+m_h$ is the exciton mass. The composite field operator $\mathcal{O}$ corresponds to the singlet--singlet channel, $(S_e,S_h)=(0,0)$.
The $(1,1)$-channel coupling is assumed to be natural; logarithmic 2D
running suppresses it at halo scales, so it decouples at leading order (LO).
This leading-order $s$-wave contact theory requires no independent
three-body counterterm~\cite{HS, Platter}. It has one parameter,
$B_2(d)$, and zero-range binding ratios are dimensionless universal numbers.

For the Lagrangian \eqref{eq:Lint}, the dimeron self-energy matches that of spinless bosons. Electron and hole singlet recoupling in one-exciton exchange reduces the three-body kernel by $c=(1/2)^2=1/4$ at fixed $B_2$. The kernel is proportional to the identity in spectator spin, giving a scalar STM-type equation \cite{Skorniakov:1957kgi,Braaten:2004rn} in the $(S_e,S_h)=(\tfrac12,\tfrac12)$ sector. The derivation is given in the Supplemental Material \cite{SM}, Sec.~\ref{app:feyn}.

The resulting LO bound-state equation for three excitons is the 
2D boson equation \cite{HS} with the kernel multiplied by $c=1/4$:
\begin{equation}
F(p) = \int_0^\infty \! 
\frac{c\;4q\,F(q)\,dq}
{\ln\!\big(\tfrac{3q^2}{4}+B_3\big)\,
\sqrt{(p^2+q^2+B_3)^2 - p^2 q^2}}\,,
\label{eq:stm}
\end{equation}
where energies and momenta are expressed in units of $B_2$ and $\sqrt{M_XB_2}$, respectively.
We solve Eq.~(\ref{eq:stm}) as a symmetric integral eigenvalue problem,
locating the energies $B_3$ at which an eigenvalue equals unity.

\begin{figure}[t]
\centering
\includegraphics[width=\columnwidth]{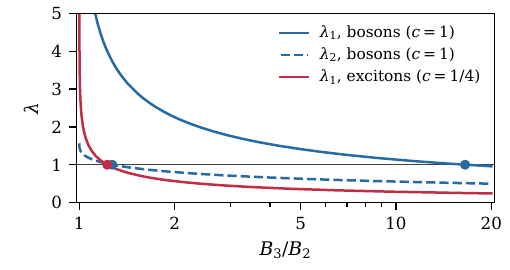}
\caption{Eigenvalues of the integral operator in Eq.~(\ref{eq:stm}) vs.\ trimer
energy. Bound states occur at $\lambda=1$. Blue: identical bosons ($c=1$),
with $B_3=16.5227\,B_2$ and $1.27041\,B_2$~\cite{HS}. Red: exciton case
with spin recoupling ($c=1/4$), with one resolved triexciton at $B_3=1.22568\,B_2$.}
\label{fig:stm}
\end{figure}

The eigenvalues crossing unity are shown in Fig.~\ref{fig:stm} for the
two cases $c=1$ and $c=\frac14$.
The universal 2D boson benchmarks at $c=1$ are
$B_3^{(0)}=16.522688\,B_2$ and $B_3^{(1)}=1.2704091\,B_2$  to
the displayed precision~\cite{Bruch,nielsen1999structure,HS}.

For $c=\frac14$, the LO theory has exactly one triexciton bound-state multiplet.
It has $L=0$ and four degenerate spin-projection states in the
$(S_e,S_h)=(\tfrac12,\tfrac12)$ sector.
The largest eigenvalue $\lambda_1(B_3)$ diverges
logarithmically as $B_3\to B_2^+$.
Hence a triexciton must exist for any $c>0$.
The universal binding energy is
\begin{equation}
B_3=1.2256847162(1)\,B_2
\end{equation}
to the quoted numerical precision in the LO equation, independently of
$\sigma$ at fixed $B_2$. Sections \ref{app:stm-validation} and \ref{app:stm-uniqueness} in the Supplemental Material \cite{SM} contain a discussion
of the numerical convergence and
a proof that this is the only bound state.

There are two consequences. First, at LO the triexciton and biexciton unbind at the same
critical separation. Second, if the microscopic single-valley triexciton
is unbound at small layer separation, its near-threshold binding implies a
reentrant stability domain. The near-threshold EFT does not determine that
small-$d$ spectrum; establishing reentrance and locating a lower boundary
require a microscopic calculation.
The natural $(1,1)$ channel produces logarithmically suppressed
corrections of order $1/\ln(E_0/B_2)\sim(d_c-d)/K$.
Finite-range and dipolar-tail corrections also vanish in the halo limit,
but their momentum dependence requires separate matching; since the LO relative separation energy $(B_3-B_2)/B_2=0.2257$ is finite, the conclusion is parametrically robust
in a finite window below $d_c$.


\textit{\texorpdfstring{$N$}{N}-exciton bound states.} Next we consider multiexciton droplets---bound states of more than three excitons.
We adapt the renormalization-group-improved mean-field approach of HS~\cite{HS}.
Eliminating the auxiliary field, 
the Hamiltonian can be written as
\begin{equation}
H=\int d^2x\left[\frac12|\nabla\psi_{\alpha a}|^2
-\frac{g(R)}{2}\big|\frac{1}{2}\epsilon^{\alpha\beta}\epsilon^{ab}\psi_{\alpha a}\psi_{\beta b}\big|^2\right],
\label{eq:Hspin}
\end{equation}
where $R$ is the length scale of the droplet.
To determine the running coupling $g(R)$, we note that the exciton pair potential generated by Eq.~(\ref{eq:Hspin}) is  $-g P^{(00)}\delta^{(2)}(\mathbf r)$.
The coupling in this normalized resonant channel thus obeys the bosonic
running law \cite{HS}
\begin{equation}
\frac{d g}{d\ln R}=\frac{g^2}{2\pi},
\label{eq:running-droplet}
\end{equation}
which is easily integrated to obtain $g(R)$.

We now write $\psi_{\alpha a}(x)=\Phi(x)\chi_{\alpha a}$ with
$\mathrm{tr}(\chi^\dagger\chi)=1$ and $\int d^2x|\Phi|^2=N$.
A uniform spinor suffices for the optimum of this mean-field functional:
spatial variation costs gradient energy without increasing the maximal
local attractive weight. Since $\epsilon^{\alpha\beta}\epsilon^{ab}
\chi_{\alpha a}\chi_{\beta b}=2\det\chi$, one obtains
\begin{equation}
E[\Phi,\chi]=\int d^2x\left[\frac12|\nabla\Phi|^2
-\frac{g(R)}{2}|\det\chi|^2|\Phi|^4\right].
\label{eq:Efunc}
\end{equation}
If $\lambda_1,\lambda_2$ are the singular values of $\chi$, then
$s=|\det\chi|^2=\lambda_1^2\lambda_2^2\leq1/4$ subject to
$\lambda_1^2+\lambda_2^2=1$. Equality holds for equal singular values;
one representative is $\chi=\epsilon/\sqrt2$. A rank-one spinor has
$s=0$ and no attraction in this channel. 
The optimum $s=1/4$ reduces the attractive term in the energy functional
\eqref{eq:Efunc} by a factor of four compared to 2D bosons.
Using the radial ansatz $\Phi(r)=\sqrt{N/(2\pi C)}\,f(r/R)/R$ and
minimizing with respect to the 
droplet length scale $R$ and its radial shape
$f$ as in \cite{HS} (see Supplemental Material \cite{SM}, Sec.~\ref{app:droplets}),
we obtain the mean-field predictions
\begin{align}
{B_{N+1}}/{B_N}&\longrightarrow 8.567^{1/4}\simeq1.711,\nonumber\\
{R_{N+1}}/{R_N}&\longrightarrow 0.3417^{1/4}\simeq0.765,
\label{eq:exasymp}
\end{align}
which apply in the window $1\ll N\ll N_{\rm crit}$. 
Here $R_N$ is the optimized radial scale,
proportional to the rms radius at this order. The corresponding single-exciton
separation fraction is $S_N/B_N\to1-1/1.711\simeq0.416$, about $42\%$
of the total binding, compared with
$88\%$ for identical bosons~\cite{HS}. This may make it easier to reach the universal regime in exciton systems compared to 2D bosons, where the droplets become non-universal already for relatively small values of $N$ \cite{blume2005threshold,lee2006large}.

Requiring the droplet radius to exceed the interaction range $\ell$ gives
\begin{equation}
N_{\rm crit}\simeq3.72\ln(R_2/\ell)
\simeq{1.9\,K}/{(d_c-d)}.
\label{eq:ncrit}
\end{equation}
Thus the universal window grows without bound as $d\to d_c^-$.
A natural, non-resonant $(1,1)$ interaction changes the effective
coupling and leading growth exponent by relative terms of order
$N/N_{\rm crit}$ within this argument. Corrections to adjacent-$N$
ratios have the same order
(see Supplemental Material \cite{SM}, Sec.~\ref{app:droplets} for more details). At $N$ comparable to
$N_{\rm crit}$ the zero-range description loses control; it does not
determine the subsequent dense electron--hole phase.
Equation~(\ref{eq:exasymp}) is a large-$N$ mean-field result. Its accuracy
at small $N$, where spin and spatial correlations matter, must be assessed
separately from finite-range and numerical errors.


\textit{Comparison to variational few-body results.} 
Next we compare the large-$N$ result to explicit few-body calculations for $N=3$--$8$.
We solve the singlet-only exciton Hamiltonian using correlated Gaussians
with explicit electron and hole spins in selected $L=0$ trial sectors
with the minimum allowed total electron and hole spins. The regulated interaction is
calibrated to the singlet dimer binding $B_s=B_2$, with the $(1,1)$-channel
interaction set to zero. Its Gaussian range $r_0$ defines the dimensionless range
parameter $\epsilon=M_XB_2r_0^2/\hbar^2$. 

The calculations cover
$N=3$--$8$ at five interaction ranges, $\epsilon=10^{-2}$ down to $10^{-4}$.
Supplemental Material \cite{SM}, Sec.~\ref{app:uncertainty} specifies the trial spaces, convergence
checks and empirical uncertainty estimates.
The factor $c=1/4$ describes spin recoupling in the three-body STM
exchange kernel. The correlated-Gaussian calculation explicitly retains
$P^{(00)}_{ij}$, projecting both electron and hole pairs onto spin
singlets 
without an additional overall spin weight.

Table~\ref{tab:boson-exciton} compares published zero-range boson
energies~\cite{BP} with exciton results extrapolated to the zero-range limit. Boson errors include
statistical and walker-population extrapolation contributions. Exciton
intervals combine numerical uncertainty and compatible contact-limit extrapolations
(see Supplemental Material \cite{SM}, Sec.~\ref{app:uncertainty} for more details). 

The trimer provides an independent check against the STM solution:
extrapolation to $\epsilon\to0$ gives $B_3/B_2\simeq1.2259$, with
the compatible zero-range uncertainty interval $[1.225515,1.226181]$
containing the STM value $1.2256847$. 
For the tetraexciton, the contact-limit uncertainty interval
$[3.315673,3.339062]$ for $B_4/B_2$ lies entirely above $2$,
placing the state below the biexciton--biexciton threshold
 $E=-2B_2$.
Since $B_3<2B_2$, it also lies below the
triexciton--exciton threshold within the calculated model.
The five-range tetraexciton sequence is nonmonotonic, with growing
numerical allowances at small $\epsilon$; it does not resolve the
direction of approach to the contact limit. Supplemental Material \cite{SM}, Sec.~\ref{app:uncertainty}
also gives archived finite-range boson controls.

\begin{table}[t]
\centering
\begin{tabular}{ccc}
\toprule
$N$ & Boson $B_N/B_2$ & Exciton $B_N/B_2$ \\
\midrule
3 & $1.65225(2)\times10^{1}$
  & $1.2259^{+0.0006}_{-0.0004}$ \\
\addlinespace[0.2em]
4 & $1.9720(1)\times10^{2}$
  & $3.324^{+0.016}_{-0.009}$ \\
\addlinespace[0.2em]
5 & $2.0745(1)\times10^{3}$
  & $4.678^{+0.287}_{-0.035}$ \\
\addlinespace[0.2em]
6 & $2.0471(1)\times10^{4}$
  & $10.43^{+0.91}_{-0.20}$ \\
\addlinespace[0.2em]
7 & $1.9462(1)\times10^{5}$
  & $15.53^{+0.86}_{-0.35}$ \\
\addlinespace[0.2em]
8 & $1.8070(1)\times10^{6}$
  & $32.03^{+4.48}_{-1.17}$ \\
\bottomrule
\end{tabular}
\caption{Boson ground states from Table~I of
Bazak and Petrov~\cite{BP} and singlet-only
exciton bindings for $N=3$--$8$.
Exciton central values are extrapolated to the zero-range limit;
superscripts and subscripts give the combined
numerical and contact-limit uncertainties
(cf.\ Supplemental Material \cite{SM}, Sec.~\ref{app:uncertainty}). 
}
\label{tab:boson-exciton}
\end{table}

\begin{figure}[t]
\centering
\includegraphics[width=\columnwidth]{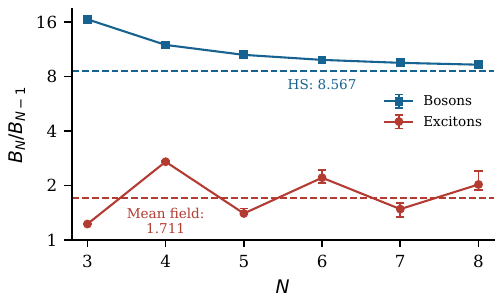}
\caption{Binding-energy ratios for successive particle numbers, $B_N/B_{N-1}$. Boson
$N=3$ is the STM ground state~\cite{HS}; $N=4$--$8$ are the zero-range results of Bazak and Petrov~\cite{BP}. Exciton markers are
extrapolated to the zero-range limit.
Their error bars are combined
numerical and contact-limit uncertainties. 
Boson errors are smaller than the markers at this
scale. 
Dashed lines show the HS boson asymptote and the spinor mean-field prediction,
Eq.~(\ref{eq:exasymp}).}
\label{fig:BNplot}
\end{figure}

In Fig.~\ref{fig:BNplot}, the bosonic ratios decrease toward the HS
asymptote from above. In the exciton sequence the adjacent ratios alternate:
adding an even-numbered exciton produces a larger adjacent binding ratio
than adding an odd-numbered one. This is qualitatively consistent with enhanced
singlet pairing. A similar behavior is observed in atomic nuclei \cite{Dobaczewski:2000da,broglia2013fifty}.
The oscillations and conditional estimates of range uncertainty preclude a precise test of
large-$N$ convergence from $N\leq8$ alone.



\textit{Conclusion and outlook.} An indirect biexciton near its dissociation threshold is a halo dimer
that provides a controlled starting point for universal few-exciton
theory. In the spin-degenerate model, singlet--singlet recoupling reduces
the leading-order three-body kernel by $c=1/4$, yielding exactly one
triexciton multiplet with $B_3/B_2=1.2256847$ for any fixed positive
constituent mass ratio.

Variational calculations through $N=8$ show weaker binding than identical bosons at fixed $B_2$ and a pronounced even--odd pattern. 
The spinor mean-field extension of the HS argument \cite{HS} predicts $B_{N+1}/B_N\to1.711$ for $1\ll N\ll N_{\rm crit}$; the few-body ratios show a trend toward this value. For universal clusters stable against fragmentation, fixed-$N$ separation energies scale with $B_2$ and vanish at $d_c$ at leading order. The experimental observation of multiexciton droplets following these scaling laws would provide convincing evidence for  universality in the physics of bilayer excitons for $d$ near $d_c$.


Several extensions are natural. Restoring the $(1,1)$ interaction
would allow a study of $B_N/B_2$ as a function of $B_t/B_s$, with
$B_s=B_2$ the singlet dimer binding and $B_t$ the triplet-channel dimer
binding. 
A repulsive triplet interaction
should also be investigated. Because it has no physical triplet dimer,
it must be specified by a scattering parameter or a renormalized
coupling. 
In either case,
the lowest allowed fragmentation threshold must be tracked as the
channel interaction changes. Work in these directions 
is under way \cite{JulianLong}.
Beyond-mean-field calculations determine the
binding-energy prefactor, breathing dynamics, and universal excited states for scalar 2D boson
droplets~\cite{Petrov2025,Suchorowski:2025mcq}; extending these results to the exciton spinor
requires a separate fluctuation analysis.

Charged complexes provide a complementary direction: a trion contains
two electrons and one hole, or two holes and one electron, while a
charged biexciton contains five carriers. These require an explicit
unpaired carrier and a charged-sector treatment beyond the neutral
exciton-only theory used here. Microscopic calculations find very weak
small-$d$ triexciton binding in an infinitely heavy-hole, collinear
approximation~\cite{WRG2022}. The finite-mass small-$d$ spectrum remains
outside this EFT. If the triexciton is unbound there, its near-threshold
binding implies a reentrant stability window.
Further work could determine that spectrum and any lower
stability boundary, search for excited tetraexcitons, and quantify the
effects of the dipolar tail and spin splittings on experimental
accessibility.


\textit{Acknowledgments.}\ J.F. and H.-W.H. are supported by the Deutsche Forschungsgemeinschaft (DFG, German Research Foundation), Project-ID 279384907, SFB 1245.
The work of D.T.S. is supported, in
part, by the U.S.\ DOE Grant No.\ DE-SC0009924.

\textit{AI use disclosure}\ The authors acknowledge the use of Anthropic's Claude Fable 5 and OpenAI's ChatGPT-5.6 Sol to assist with code development, cross-checking analytical derivations and numerical calculations. The authors reviewed the output and take full responsibility for the content of the manuscript. 

\bibliography{literature}

\clearpage 

\appendix

\counterwithout*{equation}{section}

\onecolumngrid
\begin{center}
\textbf{\large Supplemental Material}
\end{center}

\renewcommand{\thefigure}{S\arabic{figure}}
\setcounter{figure}{0}

\renewcommand{\theequation}{S\arabic{equation}}
\setcounter{equation}{0}

\renewcommand{\thesection}{S\arabic{section}}
\setcounter{section}{0}

\setcounter{secnumdepth}{3}



\section{STM equation for a triexciton with a singlet pair interaction}
\label{app:feyn}
\begingroup
\renewcommand{\theHequation}{singlet.\arabic{equation}}
\renewcommand{\theHfigure}{singlet.\arabic{figure}}

A triexciton with binding energy $B_3>B_2$ appears as a pole below the
exciton--biexciton threshold. We derive the bound-state equation in the
three-body center-of-mass frame, using $\hbar=M_X=1$ and keeping $B_2$ explicit.

\subsection{The singlet dimeron}

For exciton spin indices $I=(\alpha,a)$ and $J=(\beta,b)$, the singlet
tensor in Eq.~\eqref{eq:Lint} is
$S_{IJ}=\epsilon^{\alpha\beta}\epsilon^{ab}/2$.
It is symmetric and normalized by $\sum_{IJ}|S_{IJ}|^2=1$.
The two attachments to $\mathcal O=S_{IJ}\psi_I\psi_J$ give the vertex
$igS_{IJ}$. The free exciton and bare dimeron propagators are
$i\delta_{IJ}/(p_0-p^2/2+i0)$ and $i\Delta_0=-2i/g$.

For a dimeron of energy $P_0$ and momentum $\mathbf P$, write
$u=P^2/4-P_0-i0$. Integrating the relative energy of the two excitons
with momenta $\mathbf P/2\pm\boldsymbol\ell$ gives the amputated bubble
\begin{equation}
 \vcenter{\hbox{\begin{tikzpicture}[x=1cm,y=1cm,line width=.65pt,
   dimer/.style={double=white,double distance=1.5pt},
   every node/.style={font=\small,inner sep=1pt}]
   \draw[dimer] (-.83,0) -- (0,0);
   \draw[dimer] (1.22,0) -- (2.05,0);
   \draw (.61,0) circle[radius=.61cm];
   \fill (0,0) circle (1.6pt) (1.22,0) circle (1.6pt);
   \node[above] at (.61,.61) {$\psi_{\alpha a}$};
   \node[below] at (.61,-.61) {$\psi_{\beta b}$};
   \node[below] at (-.42,-.07) {$igS_{IJ}$};
   \node[below] at (1.64,-.07) {$igS_{IJ}$};
 \end{tikzpicture}}}
 =\frac{ig^2}{2}\,J_\Lambda(u),\qquad
 J_\Lambda(u)=\int_{|\boldsymbol\ell|<\Lambda}
 \frac{d^2\ell}{(2\pi)^2}\,\frac{1}{\ell^2+u}
 =\frac{1}{4\pi}\ln\frac{\Lambda^2+u}{u}.
\end{equation}
The identical internal lines give the symmetry factor $1/2$.
Bubble resummation yields $(g^2\Delta)^{-1}=-1/(2g)+J_\Lambda(u)/2$;
the biexciton pole fixes $1/g=J_\Lambda(B_2)$.
Subtracting at this pole gives the dressed propagator
\begin{equation}
 \frac{1}{g^2\Delta(P_0,\mathbf P)}
 =\frac12\lim_{\Lambda\to\infty}\big[J_\Lambda(u)-J_\Lambda(B_2)\big]
 =-\frac{1}{8\pi}\ln\frac{u}{B_2}.
 \label{eq:dimprop}
\end{equation}

\subsection{Exchange kernel and bound-state equation}

One-exciton exchange replaces a constituent of the singlet pair by the
incoming spectator. Contracting the exchanged spin $K=(\sigma,s)$ gives
\begin{equation}
 \sum_K S_{IK}S^*_{JK}
 =\left(\frac12\sum_\sigma\epsilon^{\alpha\sigma}\epsilon^{\beta\sigma}\right)
  \left(\frac12\sum_s\epsilon^{as}\epsilon^{bs}\right)
 =\frac14\,\delta_{\alpha\beta}\delta_{ab}
 \equiv c\,\delta_{IJ}.
 \label{eq:exch}
\end{equation}
Each carrier singlet contributes a factor $1/2$; the identical-field
attachments are already included in $igS_{IJ}$.
The kernel is therefore the same scalar operator for all four spectator
spin projections in the $(S_e,S_h)=(\tfrac12,\tfrac12)$ sector.

Let $-i\mathcal T_E(\mathbf p,\mathbf k)$ denote the amputated scattering
diagram for a fixed spin projection, analytically continued to $E<-B_2$.
With the spectators on shell, the exchanged exciton has momentum
$-\mathbf p-\mathbf q$, giving
$Z_E(\mathbf p,\mathbf q)=cg^2/(E-p^2-q^2-\mathbf p\cdot\mathbf q)$.
The intermediate spectator pole fixes $q_0=q^2/2$, leaving
$\Delta_E(q)\equiv\Delta(E-q^2/2,-\mathbf q)$.
We now project onto the $s$ wave:
\begin{equation}
 Z_{E,0}(p,q)\equiv\int_0^{2\pi}\frac{d\varphi}{2\pi}\,
 Z_E(\mathbf p,\mathbf q)
 =-\frac{cg^2}{\sqrt{(p^2+q^2-E)^2-p^2q^2}},
 \label{eq:stm-exchange}
\end{equation}
where $\varphi$ is the angle between $\mathbf p$ and $\mathbf q$.
Defining $\mathcal T_{E,0}$ by averaging over the angle between
$\mathbf p$ and $\mathbf k$, the exchange series in
Fig.~\ref{fig:stm-ladder} becomes
\begin{equation}
 \mathcal T_{E,0}(p,k)=Z_{E,0}(p,k)
 +\int_0^\infty\frac{q\,dq}{2\pi}\,
 Z_{E,0}(p,q)\,\Delta_E(q)\,\mathcal T_{E,0}(q,k).
 \label{eq:stm-scattering}
\end{equation}

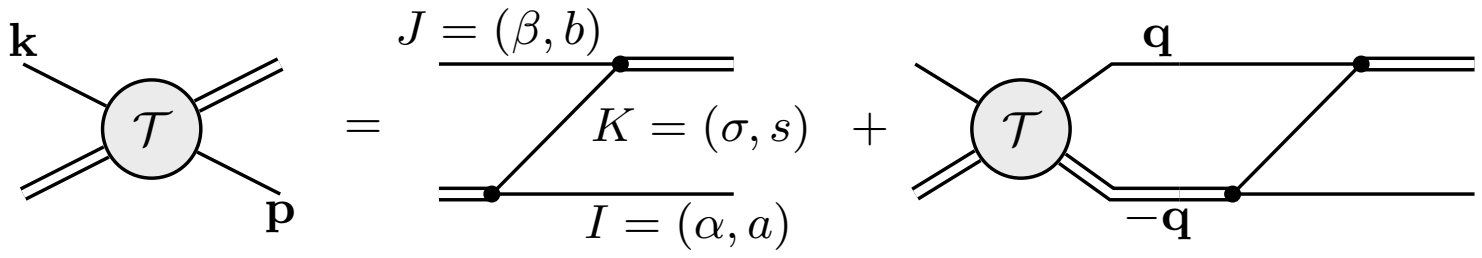
\begin{figure}[htbp]
\centering
\begin{tikzpicture}[x=1cm,y=1cm,line width=.65pt,
  every node/.style={font=\small,inner sep=1.2pt},
  dimer/.style={double=white,double distance=1.5pt},
  blob/.style={circle,draw,fill=black!8,minimum size=6.5mm,inner sep=0pt},
  pics/exchange/.style={code={
    \coordinate (-d) at (0,-.43);
    \coordinate (-x) at (0,.43);
    \coordinate (-out) at (1.95,-.43);
    \draw[dimer] (-d) -- (.35,-.43);
    \draw (-x) -- (1.20,.43);
    \draw (.35,-.43) -- coordinate[midway] (-exchanged) (1.20,.43);
    \draw (.35,-.43) -- (-out);
    \draw[dimer] (1.20,.43) -- (1.95,.43);
    \fill (.35,-.43) circle (1.6pt) (1.20,.43) circle (1.6pt);
  }}]
  \node[blob] (full) at (1.55,0) {$\mathcal T$};
  \draw[dimer] (.70,-.43) -- (full);
  \draw (.70,.43) node[above] {$\mathbf k$} -- (full);
  \draw[dimer] (full) -- (2.40,.43);
  \draw (full) -- (2.40,-.43) node[below] {$\mathbf p$};
  \node at (2.95,0) {$=$};
  \pic (tree) at (3.45,0) {exchange};
  \node[above] at ([xshift=4mm]tree-x) {$J=(\beta,b)$};
  \node[below] at ([xshift=-3mm]tree-out) {$I=(\alpha,a)$};
  \node[right=5pt] at (tree-exchanged) {$K=(\sigma,s)$};
  \node at (6.30,0) {$+$};
  \node[blob] (iter) at (7.30,0) {$\mathcal T$};
  \draw[dimer] (6.60,-.43) -- (iter);
  \draw (6.60,.43) -- (iter);
  \pic (last) at (8.35,0) {exchange};
  \draw[dimer] (iter) -- (7.90,-.43) -- (last-d);
  \draw (iter) -- (7.90,.43) -- (last-x);
  \node[below] at (8.20,-.43) {$-\mathbf q$};
  \node[above] at (8.20,.43) {$\mathbf q$};
\end{tikzpicture}
\caption{Exciton--dimeron scattering by one-exciton exchange and its
iterations. Single and double lines denote excitons and singlet dimerons.
Summing the exchanged spin $K$ gives $c\delta_{IJ}$ with $c=1/4$
[Eq.~\eqref{eq:exch}].}
\label{fig:stm-ladder}
\end{figure}

Near an isolated $s$-wave triexciton pole, the amplitude factorizes as
$\mathcal T_{E,0}(p,k)=\mathcal N F(p)F(k)^*/(E+B_3)+\mathcal O(1)$
as $E\to-B_3$, where $F(p)$ couples the triexciton to a spectator
and a singlet dimeron with momenta $\mathbf p$ and $-\mathbf p$;
$\mathcal N$ absorbs its arbitrary normalization.
Equating residues in Eq.~\eqref{eq:stm-scattering} removes the regular
exchange term. Using Eq.~\eqref{eq:dimprop} with $u=B_3+3q^2/4$
then gives the bound-state equation
\begin{equation}
 F(p)=4c\int_0^\infty
 \frac{q\,dq\, F(q)}
 {\ln\!\big[(B_3+3q^2/4)/B_2\big]\,
  \sqrt{(B_3+p^2+q^2)^2-p^2q^2}},\qquad 4c=1 .
 \label{eq:stm-radial}
\end{equation}
Both the projected exchange and the dimeron propagator are negative
at the pole. Their product gives the positive kernel, with the factor
$4=8\pi/(2\pi)$ from the propagator and radial measure.
Measuring energies in $B_2$ and momenta in $\sqrt{M_XB_2}$ gives
Eq.~\eqref{eq:stm}.

\subsection{Numerical solution}
\label{app:stm-validation}

At a trial binding energy $B>B_2$, let $q_i,w_i$ be quadrature nodes and
weights for $dq$. Defining
$h_i=w_i q_i/\ln[(B+3q_i^2/4)/B_2]$ and
$v_i=\sqrt{h_i}\,F(q_i)$ gives the symmetric problem
\begin{equation}
 \lambda(B)v_i=\sum_j
 \frac{\sqrt{h_i h_j}\,v_j}{\sqrt{(B+q_i^2+q_j^2)^2-q_i^2q_j^2}} .
\end{equation}
A crossing $\lambda(B_3)=1$ determines the binding energy.
For Table~\ref{tab:stm-convergence}, we map Gauss--Legendre nodes
$x\in(0,1)$ to $q=2\tan(\pi x/2)$
in units of $\sqrt{M_XB_2}$, including the Jacobian in the weights.
Tracking the two largest eigenvalues at 80 geometrically spaced energies
in $B/B_2\in[1+10^{-12},10]$ and refining their crossings gives one
crossing at each quadrature order.
At the closest sampled energy,
$q_{\rm IR}=\sqrt{4(B/B_2-1)/3}=1.15\times10^{-6}$ lies below
the first node, $q_{\min}=2.83\times10^{-5}$, even for $n_q=400$.
The exact state count therefore relies on the continuum argument below.

\begin{table}[htb]
\centering
\begin{tabular}{cr}
\toprule
Quadrature order $n_q$ & $B_3/B_2$ \\
\midrule
260 & $1.22568471618894$ \\
320 & $1.22568471618326$ \\
400 & $1.22568471618083$ \\
\bottomrule
\end{tabular}
\caption{Singlet triexciton binding energy from the LO STM equation.
The displayed digits resolve the change with quadrature order $n_q$.
Finite-range and dipolar effects are outside this numerical error estimate.}
\label{tab:stm-convergence}
\end{table}

\subsection{Uniqueness of the triexciton bound state}
\label{app:stm-uniqueness}

It suffices to count orbital states for one spin projection: the four
projections are degenerate [Eq.~\eqref{eq:exch}], while sectors with
$S_e=3/2$ or $S_h=3/2$ are free because all singlet--singlet pair projectors
vanish.

\emph{The $s$ wave.}
In the units of Eq.~\eqref{eq:stm}, set $\beta=B/B_2>1$,
$t=p^2/\beta$, $u=q^2/\beta$, and
$L_\beta(t)=\ln\beta+\ln(1+3t/4)$.
The symmetric kernel acting on $F(\sqrt{\beta t})/\sqrt{L_\beta(t)}$
in $L^2(0,\infty;dt)$ is
\begin{equation}
 K_\beta(t,u)=\frac{1}{2D\sqrt{L_\beta(t)L_\beta(u)}},
 \qquad A=1+t+u,\quad D=\sqrt{A^2-tu}.
 \label{eq:stm-unique-kernel}
\end{equation}
Schur's test bounds the operator with kernel $1/(t+u)$ by $\pi$.
Since $1/(2D)\leq1/[\sqrt{3}(t+u)]$ and $L_\beta^{-1/2}$ is bounded
and vanishes at infinity, Hilbert--Schmidt truncations converge in norm;
thus $K_\beta$ is compact.

Separate the threshold singularity as
\begin{equation}
 K_\beta(t,u)=\phi_\beta(t)\phi_\beta(u)+R_\beta(t,u),\qquad
 \phi_\beta(t)=\frac{1}{(1+t)\sqrt{2L_\beta(t)}}.
\end{equation}
Put $s=t+u$ and $C=4(2/\sqrt{3}-1)$.
Using $L_\beta(t)\geq6t/(8+3t)$,
$(1-z)^{-1/2}\leq1+Cz$ for $0\leq z\leq1/4$,
$t(8+3t)/(1+t)^2\leq16/5$, and $tu\leq s^2/4$, followed by
Schur's test and the min--max principle on $\phi_\beta^\perp$, gives
\begin{equation}
 \begin{aligned}
 0\leq sR_\beta(t,u)
 &\leq\frac{4}{15}+\frac{Cs^2(16+3s)}{48(1+s)^3}\leq r_*,\\
 \lambda_2(K_\beta)&\leq\|R_\beta\|\leq\pi r_*<0.984,
 \qquad r_*=\frac{4}{15}+\frac{C}{9}\left(\frac{32}{39}\right)^2.
 \end{aligned}
 \label{eq:stm-second-bound}
\end{equation}
The largest eigenvalue is simple, continuous, and strictly decreasing
in $\beta$: the kernel is strictly positive, decreases pointwise,
and depends continuously on $\beta$ in operator norm.
Since $\|\phi_\beta\|^2=(2/3)\ln[1/\ln\beta]+\mathcal O(1)$ as
$\beta\downarrow1$, the bounded remainder implies $\lambda_1\to\infty$
at threshold. The bound $\|K_\beta\|\leq\pi/(\sqrt{3}\ln\beta)$ gives
$\lambda_1\to0$ as $\beta\to\infty$.
Thus exactly one $s$-wave eigenvalue crosses unity.

\emph{Higher partial waves.}
For integer $m\ne0$, angular projection gives
$K_{\beta,m}=K_\beta[-\sqrt{tu}/(A+D)]^{|m|}$.
Using $D/A\geq\sqrt{3}/2$ and the same logarithm bound yields
\begin{equation}
 s|K_{\beta,m}(t,u)|\leq\frac{C}{12}\frac{s(8+3s/2)}{(1+s)^2}
 \leq\frac{8C}{39},\qquad
 \|K_{\beta,m}\|\leq\frac{8\pi C}{39}<0.4 .
\end{equation}
Hence no higher partial wave can bind. The unique $s$-wave level gives
one multiplet with four degenerate spin projections.

\endgroup

\section{Spinor droplet calculation and relation to Hammer--Son}
\label{app:droplets}

For the radial ansatz $\Phi(r)=\sqrt{N/(2\pi C)}\,f(r/R)/R$, the
minimizing scale is denoted by $R_N$. A fixed profile convention makes
ratios of these scales equal to ratios of rms radii at this order. Define
\begin{equation}
A=\int_0^\infty d\rho\,\rho[f'(\rho)]^2,\quad
B_f=\int_0^\infty d\rho\,\rho f^4(\rho),\quad
C=\int_0^\infty d\rho\,\rho f^2(\rho).
\label{ABC}
\end{equation}
We denote the quartic shape integral by $B_f$ to distinguish it from a
binding energy. Replacing $g$ by $g(R)$,
\begin{equation}
E(R)=\frac{AN}{2CR^2}
-\frac{sB_fN^2g(R)}{4\pi C^2R^2},\qquad s=\tfrac14.
\end{equation}
At the minimum, differentiating the running coupling as well as $R^{-2}$ gives
\begin{equation}
g(R_N)-\frac{g^2(R_N)}{4\pi}
=\frac{2\pi AC}{sNB_f},\qquad
g(R_N)=\frac{2\pi AC}{sNB_f}\,[1+\mathcal O(N^{-1})].
\end{equation}
Consequently $\ln(R_2/R_N)=sNB_f/(AC)+\mathcal O(1)$.
The HS shape optimization gives $B_f/(AC)\simeq1.074$~\cite{HS}, and hence
$R_{N+1}/R_N\to\exp[-sB_f/(AC)]$ and
$B_{N+1}/B_N\to\exp[2sB_f/(AC)]$ at this order.
The requirement $R_N\gg\ell$ yields Eq.~(\ref{eq:ncrit}).

The optimized condensate has weight $1-s=3/4$ in the complementary
$(1,1)$ pair channel. A natural coupling $g_t$, with $g_t>0$ denoting
attraction as for $g$, is of order $1/\ln(R_N/\ell)$, so
$g_t/g=\mathcal O(N/N_{\rm crit})$ for $N\ll N_{\rm crit}$.
To specify the observable affected, write $y=\ln(R_2/R_N)$ and
$y_0=sNB_f/(AC)$. At leading order in $1/N$, adding the triplet channel
changes the stationarity condition to
\begin{equation}
 s\frac{2\pi}{y}+(1-s)g_t\simeq\frac{2\pi AC}{NB_f}.
\end{equation}
Expanding with $\delta y=y-y_0$ gives
\begin{equation}
 \delta y\simeq\frac{(1-s)y_0^2}{2\pi s}g_t,
 \qquad \frac{\delta y}{y_0}=\mathcal O\!\left(\frac{N}{N_{\rm crit}}\right),
 \qquad \delta y=\mathcal O\!\left(\frac{N^2}{N_{\rm crit}}\right).
\end{equation}
The leading logarithmic exponent and adjacent-$N$ ratios therefore
receive relative corrections of order $N/N_{\rm crit}$.
Individual radii and bindings are more sensitive:
$\delta\ln R_N=-\delta y$ and, at leading logarithmic order,
$\delta\ln B_N\simeq2\delta y$. The kinetic and attractive energies
cancel at leading order, and the absolute binding prefactor is not
fixed by this approximation~\cite{HS}. Thus the coupling estimate is
not a uniform bound on the relative error of each $B_N$ or $R_N$.
This derivation also does not bound beyond-mean-field or finite-$N$
corrections.

\section{Stochastic variational calculation through \texorpdfstring{$N=8$}{N=8}}
\label{app:uncertainty}
\label{sec:svm2}

At each Gaussian range $r_0$ we tune $V_0$ to the same singlet biexciton
binding $B_2$. With $\hbar=1$, the internal Hamiltonian is
\begin{equation}
 H_N=\sum_{i=1}^{N}\frac{\mathbf p_i^2}{2M_X}
 -\frac{\mathbf P_{\rm cm}^{\,2}}{2NM_X}
 -V_0\sum_{i<j}e^{-r_{ij}^2/(2r_0^2)}P^{(00)}_{ij},
 \qquad P^{(00)}_{ij}=P^s_{e,ij}\otimes P^s_{h,ij},
 \label{eq:Hreg}
\end{equation}
where $P^s_{e,ij}$ and $P^s_{h,ij}$ project the electron and hole pairs
onto their respective spin singlets. We minimize the energy in a basis of
correlated Gaussians in Jacobi coordinates, symmetrizing the spatial and
spin labels together. The trial states have $L=0$, even spatial reflection
parity and $(S_e,S_h)=(0,0)$ for even $N$ or $(\tfrac12,\tfrac12)$ for
odd $N$. For $N=7,8$ we supplement paired geometries with general Gaussians
in the electron--hole-interchange-even sector. Table~\ref{tab:numerical-settings}
gives the basis sizes.

\begin{table}[htb]
 \centering
 \small
 \setlength{\tabcolsep}{6pt}
 \begin{tabular}{c cccccc}
 \toprule
 $N$ & 3 & 4 & 5 & 6 & 7 & 8\\
 \midrule
 Generators & 1800 & 3000 & 1000--1760 & 600--960 & 1560--2320 & 1560--2306\\
 Overlap rank & 1333--1486 & 2970--3000 & 1000--1760 & 600--960 & 1560--2320 & 1560--2306\\
 \bottomrule
 \end{tabular}
 \caption{Final basis sizes across the five interaction ranges. The overlap
 rank counts modes retained at a relative eigenvalue cutoff of $10^{-11}$.}
 \label{tab:numerical-settings}
\end{table}

\begin{table}[htb]
 \centering
 \small
 \setlength{\tabcolsep}{6pt}
 \begin{tabular}{c ccccc}
 \toprule
 & \multicolumn{5}{c}{Range parameter $\epsilon=M_XB_2r_0^2$}\\
 \cmidrule(lr){2-6}
 $N$ & $10^{-2}$ & $3\times10^{-3}$ & $10^{-3}$ & $3\times10^{-4}$ & $10^{-4}$\\
 \midrule
 3 & 1.23927 & 1.23163 & 1.22833 & 1.22672 & 1.22611\\
 4 & 3.30770 & 3.32062 & 3.32187 & 3.32003 & 3.31838\\
 5 & 4.62566 & 4.66242 & 4.66805 & 4.66510 & 4.65224\\
 6 & 9.51317 & 9.98888 & 10.19473 & 10.28172 & 10.27411\\
 7 & 13.43945 & 14.47507 & 15.00135 & 15.20462 & 15.22895\\
 8 & 23.43260 & 26.95485 & 29.25708 & 30.54123 & 30.86891\\
 \bottomrule
 \end{tabular}
 \caption{Finite-range singlet-exciton bindings $b_N=B_N/B_2$. Entries are
 the best retained variational values.}
 \label{tab:uncertainty-all-ranges}
\end{table}

Table~\ref{tab:uncertainty-all-ranges} shows how the binding changes as the
interaction range decreases. For comparison, replacing the pair projectors and
spin weights by unity gives spinless control values $b_3=7.7694$ and
$b_4=27.8952$ at $\epsilon=10^{-2}$ (medians of three runs).

\emph{Numerical uncertainty.}
At fixed $\epsilon$ we estimate the missing variational binding in two ways. We double
the largest observed branch spread or binding gain from combining and
enlarging bases. We also fit power-law and exponential tails to late basis
growth and take the largest remaining gain from fits compatible with later
bindings. We use the larger of the two estimates.
This allowance extends the numerical interval upward, since enlarging
the basis can lower the energy. We add arithmetic and dimer-calibration
allowances on both sides to obtain $I_N(\epsilon)$.

\emph{Extrapolation to zero range.}
For each $N$ we fit the smallest three, four or five values of
$\epsilon=(\kappa_2r_0)^2$, where $\kappa_2=\sqrt{M_XB_2}$, using
\begin{equation}
 b_N(\epsilon)=b_0+A\epsilon,\qquad
 b_N(\epsilon)=b_0+A\epsilon+C\epsilon\ln\epsilon,\qquad
 b_N(\epsilon)=b_0+A\epsilon^p,\quad 0.25\leq p\leq2 .
 \label{eq:uncertainty-range-models}
\end{equation}
The first form keeps the leading analytic term in $(\kappa_2 r_0)^2$.
The second allows for the two-body effective range. For a weak attractive
potential of fixed shape in two dimensions, its square scales as
$r_0^2\ln(a_{\rm 2D}/r_0)$, where $a_{\rm 2D}$ is the singlet scattering
length~\cite{WernerCastin}. Since $\kappa_2 a_{\rm 2D}$ tends to a constant
in the halo limit, $\epsilon\ln(a_{\rm 2D}/r_0)
=\epsilon\ln(\kappa_2 a_{\rm 2D})-\tfrac12\epsilon\ln\epsilon$ motivates
both terms in the fit. The third form tests how much the inferred
zero-range binding changes if the approach over the five sampled ranges
is slower or faster than linear. Its exponent is empirical.

We retain fits with at least one residual degree of freedom and predictions
inside every numerical interval in the fit window. The span of their
intercepts defines the contact-limit uncertainty interval $Z_N$. For $N=4,6,7,8$ its upper
endpoint occurs at $p=0.25$, so it depends on the allowed exponent range.
For $N=3$ the interval $[1.225515,1.226181]$ contains the independent
STM result. Table~\ref{tab:boson-exciton} reports 
extrapolated zero-range central estimates.
The quoted uncertainty interval is the smallest interval
containing both $I_N(10^{-4})$ and $Z_N$.
For the adjacent ratios $b_N/b_{N-1}$ in Fig.~\ref{fig:BNplot}, we divide
the lower numerator by the upper denominator for the lower endpoint and
reverse the choices for the upper endpoint, with $b_2=1$. These estimates
are conditional on the trial spaces and range dependences tested.

\end{document}